\documentclass[conference]{IEEEtran} %conference

\IEEEoverridecommandlockouts
\usepackage{lipsum}
\usepackage{amsmath}     % 提供增强数学公式环境，如 equation, align 等
\usepackage{amssymb}     % 提供更多数学符号，如 \mathbb, \triangleq 等
\usepackage{amsthm}      % 提供 theorem, lemma, proof 等定理环境
\usepackage{mathtools}   % 扩展 amsmath，提供更多数学排版工具
\usepackage{bm}          % 提供粗体数学符号，如 \bm{x}
\usepackage{mathrsfs}    % 提供花体数学字体，如 \mathscr{F}

\usepackage{graphicx}    % 插入图片
\usepackage{epsfig}      % 支持 EPS 图片插入；较旧，通常 graphicx 已足够
\usepackage{epstopdf}    % 自动将 EPS 图片转换为 PDF
\usepackage{subfigure}   % 插入子图；较旧，但若模板已有代码依赖可保留
\usepackage{makecell}    % 表格中单元格换行与格式调整

\usepackage{algorithm}   % 提供 algorithm 浮动体环境
\usepackage{algorithmic} % 提供 algorithmic 伪代码环境

\usepackage{indentfirst} % 让每个章节后的第一段也缩进
\usepackage{cuted}       % 支持双栏文档中的跨栏公式或文本
\usepackage{stfloats}    % 改善双栏浮动体位置，允许底部双栏浮动体
\usepackage{verbatim}    % 提供 comment/verbatim 等原样输出环境
\usepackage{enumerate}   % 自定义 enumerate 编号格式

\usepackage{cite}        % 压缩并排序引用，如 [1]--[3]
\usepackage{url}         % 正确排版 URL
\usepackage{xcolor}      % 提供颜色支持

\theoremstyle{definition}              % 设置定理环境的样式为 definition：标题加粗，正文为正体

\newtheorem{proposition}{Proposition}  % 定义 Proposition 环境
\definecolor{black1}{RGB}{0,0,0}     % 定义黑色，用于普通正文颜色
\definecolor{green1}{RGB}{0,255,0}   % 定义绿色，可用于额外标记或临时修改
\definecolor{red1}{RGB}{255,0,0}   % 红色

\allowdisplaybreaks %允许多行公式（align / eqnarray）跨页断开
\begin{document}

\title{Antenna Position Optimization for Extremely Large-Scale Movable Antennas via Bandit Learning \vspace{-0.5em}}

% =========================
% Conference 版本; 注意：最终提交版本要检查是否添加了基金资助信息  
% =========================
\author{
\centering
\begin{tabular}{c}
Min Fu\IEEEauthorrefmark{1}\IEEEauthorrefmark{2}, Weifeng Zhu\IEEEauthorrefmark{3}, Shuowen Zhang\IEEEauthorrefmark{3}, and Liang Liu\IEEEauthorrefmark{3} \\
\IEEEauthorrefmark{1}Institute of Electronic Information Intelligence, the National Key Laboratory of Wireless Communications, \\ University of Electronic Science and Technology of China; 
\IEEEauthorrefmark{2}Institute for Wireless Intelligence,  Chengdu, China\\
\IEEEauthorrefmark{3}Department of Electrical and Electronic Engineering, The Hong Kong Polytechnic University\\
Emails:  fumin\_fu@uestc.edu.cn; \{eee-wf.zhu, shuowen.zhang, liang-eie.liu\}@polyu.edu.hk
\end{tabular}
 \thanks{The work of  Shuowen Zhang was supported in part by the National Natural Science Foundation of China (NSFC) under Grant 62471421, in part by the Hong Kong RGC Collaborative Research Fund Young Collaborative Research Grant (CRF-YCRG) under Grant PolyU C5002-23Y and PolyU C5101-25YF, and in part by the Hong Kong RGC General Research Fund (GRF) under Grant 15230022.}
}

%%================正文===============

\maketitle
\vspace{-1em}
\begin{abstract}

Movable antenna (MA) systems have recently emerged as a promising approach to exploit spatial channel variations. However, existing approaches require prior knowledge of the channel over the movement region and overlook the antenna repositioning cost, which is critical in extremely large-scale movable antenna (XL-MA) systems. 
In this paper, we study an online antenna position optimization problem for XL-MA-enabled uplink multi-user communication systems, under a limited repositioning-time budget and without prior channel knowledge. 
We develop a block-based two-phase protocol for online observation collection and formulate the problem as a continuum-armed bandit with mobility constraints, where all possible antenna positions are treated as arms with unknown mean rewards (i.e., ergodic sum rates). 
The objective is to design a repositioning policy that sequentially selects antenna positions based on historical observations to maximize the cumulative sum rate under the repositioning-time constraint.
To address this problem, we propose a delay-aware repositioning policy that integrates spatial discretization with stage-based successive elimination to reduce the search space and concentrate exploration on promising positions.
Simulation results show that the proposed method outperforms benchmark schemes in terms of expected regret and time-averaged sum rate.

\end{abstract}

%\begin{IEEEkeywords}
%Extremely large-scale movable antenna (XL-MA), mobility-constrained continuum-armed bandit, and antenna position optimization.
%\end{IEEEkeywords}

\vspace{-0.5em}
\section{Introduction}

The rapid evolution of wireless communication systems has driven the development of multi-antenna technologies, from conventional multiple-input multiple-output (MIMO) systems to massive MIMO and further towards extremely large-scale antenna systems \cite{LU2024Tutorial,WANG2024Tutorial}. 
Recently, movable antenna (MA) technology has emerged as a promising approach to exploit spatial channel variations via dynamic antenna repositioning \cite{ZHU2024Movable,zhu2025tutorial,ZHU2024Modeling}, also referred to as fluid antenna systems \cite{wong2022bruce}.   
Compared with conventional fixed-position antenna (FPA) architectures, MA-enabled systems provide additional spatial degrees of freedom, enabling signal-to-noise ratio enhancement \cite{MEI2024MovableAntennaa}, interference mitigation \cite{zhu2023movable}, and improved spatial multiplexing performance \cite{MA2024MIMO,shao20246d}, even with fewer active antennas.
However, antenna movement in existing MA works is limited to wavelength-scale, which has negligible impact on large-scale channel variations such as path loss and line-of-sight (LoS) availability.
To overcome the limitations, recent advances such as pinching antenna \cite{Ding2025Flexible,liu2025pinching} and extremely large-scale movable antenna (XL-MA) \cite{Fu2025MAProc,Fu2026XLMA} architectures enable antenna repositioning over much larger regions, spanning distances from a few to tens of meters (i.e., hundreds to thousands of wavelengths).
In particular, the pinching antenna architecture activates passive antennas by placing dielectric particles along a predefined one-dimensional (1D) waveguide.
In contrast, XL-MA enables antenna repositioning over large 2D regions via mechanical actuation, enhancing spatial flexibility and the exploitation of large-scale channel variations.

To fully exploit these capabilities, antenna position optimization has been extensively studied in MA systems. 
Existing approaches mainly rely on model-based optimization or data-driven learning techniques. 
Specifically, model-based methods such as alternating optimization \cite{MA2024MIMO}, gradient-based algorithms \cite{shao20246d}, and successive convex approximation \cite{Hu2025Movable} have been developed based on field-response channel models \cite{ZHU2024Modeling}, while learning-based approaches \cite{zhang2025port} improve adaptability by leveraging sufficient training data. 
In addition, statistical channel state information (CSI)-based designs have been proposed in XL-MA systems \cite{Fu2026XLMA} to reduce the overhead of frequent antenna movement and real-time channel estimation. 
These approaches are effective when instantaneous or statistical CSI is available over the movement region.
However, acquiring accurate CSI across the entire region may incur substantial measurement overhead, especially in XL-MA systems. 
Moreover, these existing MA works (e.g., \cite{Fu2025MAProc,Fu2026XLMA}) often overlook the antenna repositioning cost, which is negligible for small-scale movement but becomes significant in XL-MA systems.

\begin{figure}[t] 
    \centering
    \includegraphics[width=0.8\linewidth, height=4cm, keepaspectratio,trim={0cm 0cm 1.5cm 0cm},
    clip]{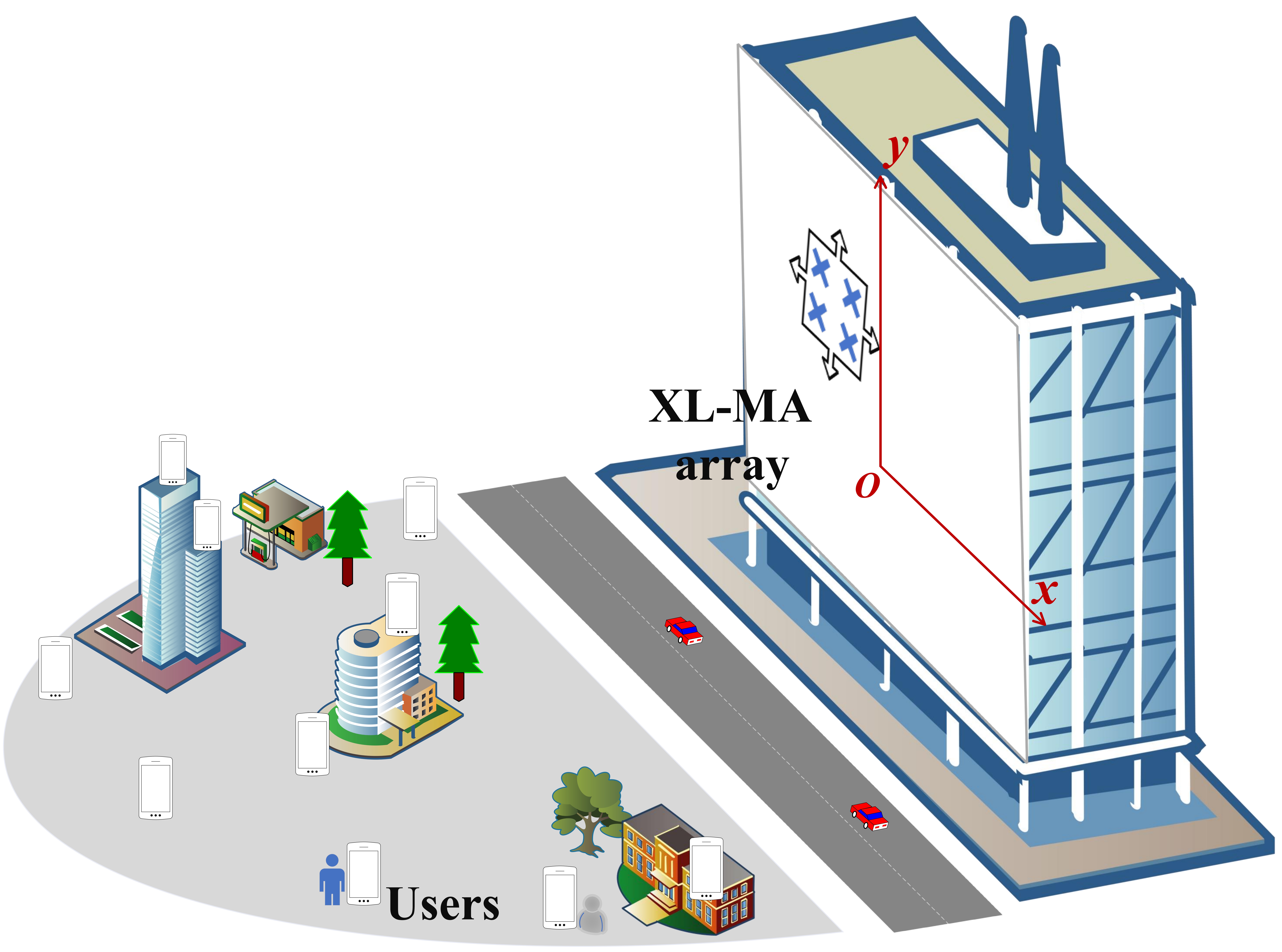} 
     \vspace{-1em}
    \caption{Illustration of the XL-MA-enabled multi-user communication system.}
    \label{fig:system_model} 
     \vspace{-2em}
\end{figure}

To address these issues, this paper studies an online antenna position optimization problem for XL-MA-enabled uplink multi-user communication systems under a limited repositioning-time budget and without prior channel knowledge.
%where a base station (BS) sequentially repositions a movable antenna array over time based on historical communication observations. 
First, we develop a block-based transmission protocol that enables data transmission and antenna repositioning in an interleaved manner for the communication performance collection of different antenna positions. 
Under this protocol, the array repositioning problem is formulated as a continuum-armed bandit with mobility constraints, where each possible antenna position corresponds to an arm with an unknown mean reward given by the ergodic sum rate.
The objective is to design a repositioning policy that adaptively determines the antenna position at each transmission block based on past observations (i.e., block-level sum rates), to maximize the cumulative sum rate, or equivalently, to minimize the expected regret with respect to an oracle policy with perfect CSI, under a given repositioning-time budget.
To solve this problem, we propose a delay-aware online array repositioning policy that combines spatial discretization with stage-based successive elimination, enabling efficient exploration on promising positions while explicitly accounting for repositioning cost. 
Simulation results show that the proposed method outperforms conventional bandit learning benchmark schemes in terms of expected regret and time-averaged sum rate.

\section{System Model and Problem Formulation}\label{sec:sys}

\begin{figure}[t] 
    \centering
    \includegraphics[width=1.05\linewidth, height=4.5cm, keepaspectratio]{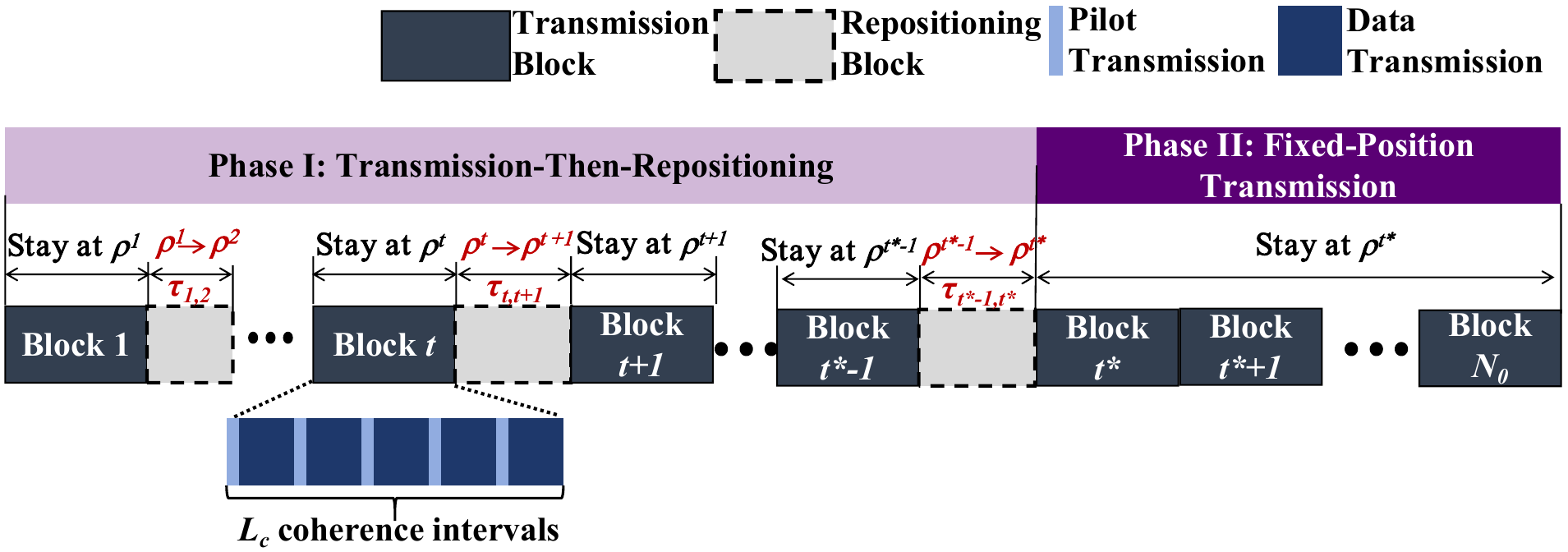} 
    \vspace{-1.5em}
    \caption{Illustration of the proposed two-phase protocol for XL-MA.}
    \label{fig:SlotStructure} 
    \vspace{-2em}
\end{figure}

%%===============
As shown in Fig.~\ref{fig:system_model}, we consider an XL-MA-enabled uplink multi-user communication system, where an XL-MA array deployed at the BS serves $K_{\text{UE}}$ single-antenna users.
The array is modeled as a uniform planar array (UPA) with $M = M_{\mathrm{H}} \times M_{\mathrm{V}}$ antenna elements, where $M_{\mathrm{H}}$ and $M_{\mathrm{V}}$ denote the number of horizontal and vertical antenna elements, respectively, with spacings $d_{\mathrm{H}}$ and $d_{\mathrm{V}}$, respectively.
With the aid of mechanical drivers, the array can be flexibly repositioned within a given region. 
In contrast to wavelength-scale MA works (e.g., \cite{MEI2024MovableAntennaa,zhu2023movable,MA2024MIMO,shao20246d}) where the movement region is in the order of signal wavelength, this paper considers an XL movement region, where the antenna array can move in a much larger region, e.g., along the surface of a building, as shown in Fig.~\ref{fig:system_model}. 
Specifically, define a 2D region $\mathcal{C} = [-D_x/2, D_x/2]\times [0, D_y]$, where the $x$- and $y$-axes represent the horizontal and vertical directions as shown in Fig.~\ref{fig:system_model}, respectively, and $D_x$, $D_y$ denote the corresponding side lengths.
In addition, the position of the antenna array is defined by the coordinate of its geometric center, which is represented by $\bm{\rho} \triangleq [\rho_x, \rho_y]^{\mathsf T} \in \mathbb{R}^2$.

In this paper, the channel statistics across the XL movement region $\mathcal{C}$, as well as the corresponding long-term communication performance (e.g., ergodic sum rate), are assumed to be unknown a priori at the BS. 
Hence, the BS needs to learn the expected performance of different antenna positions through actual data transmissions in order to identify the position that maximizes the long-term communication performance. 
To this end, in the next subsection, we design a two-phase transmission protocol for the XL-MA BS.

\subsection{XL-MA-BS Transmission Protocol}

As shown in Fig.~\ref{fig:SlotStructure}, the transmission process under the proposed protocol consists of $N_0$ transmission blocks. 
At each block $t, t = 1, \ldots, N_0$, the antenna array is positioned at $\bm{\rho}^t$ and remains fixed during data transmission.
Based on whether the antenna position is updated across blocks, the transmission process is divided into two phases.

\begin{itemize}
\item \textbf{Phase I (Transmission-Then-Repositioning):} 
In this phase, uplink data transmission and XL-MA repositioning are interleaved across transmission blocks to evaluate candidate positions based on their performance. 

Before each transmission block $t, t = 1, \ldots, N_0$, the XL-MA is positioned at $\bm{\rho}^t$ for data transmission. 
Each transmission block consists of $L_c$ coherence intervals, where the channel remains constant within each interval and varies independently across intervals. 
At the beginning of each coherence interval $l, l = 1, \ldots, L_c$, pilot transmission is performed for channel estimation, followed by data transmission. 
At  $\bm{\rho}^t$, the achievable instantaneous sum rate in each coherence interval is denoted by $R_l^t(\bm{\rho}^t)$, and the block-level performance is measured as the sum rate averaged over the $L_c$ coherence intervals within the block, i.e., 
$ R^t(\bm{\rho}^t) \triangleq \frac{1}{L_c} \sum_{l=1}^{L_c} R_l^t(\bm{\rho}^t)$.

After each transmission block $t, t = 1, \ldots, N_0$, a repositioning block follows. 
During this block, the BS determines the antenna position for the next transmission block, denoted by $\bm{\rho}^{t+1}$, based on the observed communication performance, and repositions the XL-MA if necessary, thereby incurring a repositioning-time cost denoted by $\tau_{t,t+1}$. 
The selected position may either remain unchanged (exploitation) or be updated to a different location (exploration), depending on the adopted policy.

\item \textbf{Phase II (Fixed-Position Transmission):} 
When the learning procedure terminates (e.g., due to exhaustion of the repositioning-time budget), the transmission transitions to Phase II at transmission block $t^{*}$, as determined by the adopted policy.
In this phase, the antenna array remains fixed at the selected position $\bm{\rho}^{t^{\star}}$ (pure exploitation) across all subsequent blocks; that is,
$\bm{\rho}^t = \bm{\rho}^{t^{\star}}, \forall t = t^{\star}, \ldots, N_0$.
Transmission blocks in Phase II follow the same structure as in Phase I, and the block-level performance is given by $R^t(\bm{\rho}^{t^{*}})$ for $t = t^{\star}, \ldots, N_0 $.

\end{itemize}

\vspace{-0.5em}
\subsection{Achievable Sum Rate and XL-MA Mobility Constraints}

Based on the transmission protocol, given the XL-MA position $\bm{\rho}^t$, we next characterize the block-level achievable sum rate, which serves as the performance observation for antenna position selection, and the corresponding mobility constraints due to repositioning.

\subsubsection{Block-Level Achievable Sum Rate} The following definitions of  rates applies to both Phase I and Phase II, since the transmission structure remains identical across phases.
Let 
$\mathbf{H}_{t}^{l}(\bm{\rho}^t) \triangleq [\mathbf{h}_{1,t}^l(\bm{\rho}^t), \ldots, \mathbf{h}_{K_{\mathrm{UE}},t}^l(\bm{\rho}^t)] \in \mathbb{C}^{M \times K_{\mathrm{UE}}}$ 
denote the channel matrix between the array at position $\bm{\rho}^t$ and all users at coherence interval $l$ of transmission block $t$, where $\mathbf{h}_{k,t}^l(\bm{\rho}^t)\in\mathbb{C}^{M}$ is the channel vector for user $k$.
Conditioned on $\bm{\rho}^t$, the channel realizations $\mathbf{H}_{t}^{l}(\bm{\rho}^t)$ are i.i.d. across coherence intervals.
The received uplink signal vector at the BS in this coherence interval from all users is given by
\begin{eqnarray}\label{Eq:Received_Signal}
\bm{y}_{t}^{l}
=
\mathbf{H}_{t}^{l}(\bm{\rho}^t)
\bm{P}^{1/2}
\bm{s}_{t}^{l}
+
\bm{n}_{t}^{l}, \forall l, \forall t,
\end{eqnarray}
where $\bm{s}_{t}^{l} \triangleq [s_{1,t}^{l}, \ldots, s_{K_{\mathrm{UE}},t}^{l}]^{\mathsf T} \in \mathbb{C}^{K_{\mathrm{UE}}}$ is the transmitted signal vector satisfying $\mathbb{E}\{\bm{s}_{t}^{l}(\bm{s}_{t}^{l})^{\mathsf H}\} = \mathbf{I}_{K_{\mathrm{UE}}}$. 
Moreover, $\bm{P}^{1/2} \triangleq \mathrm{diag}(\sqrt{P_1}, \ldots, \sqrt{P_{K_{\mathrm{UE}}}})\in \mathbb{C}^{K_{\text{UE}} \times K_{\text{UE}}}$ is the diagonal transmit-power matrix, where $P_k$ denotes the transmit power of user $k$. 
The noise vector $\bm{n}_{t}^{l}\in\mathbb{C}^{M}$ follows $\bm{n}_{t}^{l}\sim\mathcal{CN}(\bm{0}_M,\sigma^2\mathbf{I}_M)$, where $\sigma^2$ denotes the noise power.
Based on the received signal, the BS applies linear receive combining for multiuser, which is designed based on the channel realization $\mathbf{H}_{t}^{l}(\bm{\rho}^t)$.
In this paper, the zero-forcing (ZF) combining is adopted, where the combining matrix is given by
\begin{eqnarray}
\mathbf{W}_{t}^{l}(\bm{\rho}^t)
=
\mathbf{H}_{t}^{l}(\bm{\rho}^t)
\big(\mathbf{H}_{t}^{l}(\bm{\rho}^t)^{\mathsf H}
\mathbf{H}_{t}^{l}(\bm{\rho}^t)\big)^{-1}, \forall l, \forall t,
\end{eqnarray}
Here, we assume that perfect CSI is available at the BS via uplink pilot transmission.
Accordingly, using ZF combining, the resulting SINR for user $k$ at coherence interval $l$ of transmission block $t$ is given by
\begin{eqnarray}
\mathrm{SINR}_{k,t}^{l}(\bm{\rho}^t)
=
\frac{P_k}
{\sigma^2 \big[
(\mathbf{H}_{t}^{l}(\bm{\rho}^t)^{\mathsf H}
\mathbf{H}_{t}^{l}(\bm{\rho}^t))^{-1}
\big]_{k,k}},\forall l, \forall t,
\end{eqnarray}
As such, using ZF combining, the achievable sum rate at coherence interval $l$ of transmission block $t$ is given by
\begin{eqnarray}\label{Eq:Sum_Rate_interval}
R_{t}^{l}(\bm{\rho}^t)
=
\sum_{k=1}^{K_{\mathrm{UE}}}
\log_2 \Big(1 + \mathrm{SINR}_{k,t}^{l}(\bm{\rho}^t)\Big),\forall l, \forall t.
\end{eqnarray}
Building upon \eqref{Eq:Sum_Rate_interval}, using ZF combining, the achievable sum rate is measured at the block level by averaging over the $L_c$ coherence intervals within the block, as given by
\begin{eqnarray}\label{Eq:Sum_Rate_block}
R^t(\bm{\rho}^t)
=
\frac{1}{L_c}\sum_{l=1}^{L_c}
R_{t}^{l}(\bm{\rho}^t), \forall t.
\end{eqnarray}

Due to the randomness of channel realizations, $R^{t}(\bm{\rho}^t)$ is a random variable. 
The expected (ergodic) sum rate at position $\bm{\rho}^t$ is defined as
\begin{eqnarray}\label{Eq:expected_sumrate}
\bar{R}(\bm{\rho}^t)
=
\mathbb{E}[R^t(\bm{\rho}^t)],
\end{eqnarray}
which characterizes the long-term communication performance when the antenna array remains fixed at $\bm{\rho}^t$, which is unknown a priori.
For rapid position evaluation, $L_c$ is typically set to a small value; hence, a single block-level observation $R^t(\bm{\rho}^t)$ may not accurately estimate $\bar{R}(\bm{\rho}^t)$.

\subsubsection{XL-MA Mobility Constraints} 
In Phase I, the repositioning delay between antenna positions $\bm{\rho}^{t}$ and $\bm{\rho}^{t+1}$ is given by
\begin{eqnarray}\label{eq:repositioning_time}
\tau_{t,t+1}
=
\frac{\|\bm{\rho}^{t+1} - \bm{\rho}^{t}\|}{v_{\max}},
\end{eqnarray}
where $v_{\max}$ denotes the maximum movement speed of the array.
In addition to Phase I, expression \eqref{eq:repositioning_time} also applies to Phase II, since the antenna position remains unchanged (i.e., $\bm{\rho}^{t+1}=\bm{\rho}^{t}$), leading to $\tau_{t,t+1}=0$.
Accordingly, the total repositioning delay over the entire transmission process is constrained by a repositioning-time budget $T_{\mathrm{move}}$, i.e.,
\begin{eqnarray}\label{eq:repositioning_time_budget}
\sum_{t=1}^{N_0-1} \tau_{t,t+1} \le T_{\mathrm{move}}.
\end{eqnarray}
Constraint \eqref{eq:repositioning_time_budget} limits the cumulative antenna movement across transmission blocks and couples the antenna position decisions over time. 
As a result, the antenna position selection problem must balance the tradeoff between exploring new positions and reducing repositioning overhead.

\subsection{Online Position Optimization Problem} \label{sec:problem_formulation}

Based on the above system model, the objective is to identify the antenna position that maximizes the unknown ergodic sum rate $\bar{R}(\bm{\rho})$. 
Since the channel statistics over $\mathcal{C}$ are unknown, the BS can only obtain noisy performance observations through block-level transmissions. 
At each transmission block, it must decide whether to explore different positions to reduce performance uncertainty or to exploit positions with favorable observed performance. 
Moreover, repositioning incurs non-negligible delay, which limits the frequency of position updates. 
Therefore, the BS must balance exploration and exploitation to efficiently identify the optimal position, which naturally leads to a mobility-constrained bandit formulation.

\subsubsection{Problem Setup}

We consider $N_0$ transmission blocks, which serve as the learning rounds. 
The movement region $\mathcal{C}$ is treated as the arm space, and the reward of each arm is the block-level sum rate, which follows an unknown distribution with an unknown mean given by the ergodic sum rate.
Specifically, the BS observes the block-level sum rate $R^t(\bm{\rho}^t)$ at the end of transmission block $t$, which serves as the stochastic reward for selecting position $\bm{\rho}^t$ at block $t$.

Let $\bm{\rho}^{1:t} \triangleq (\bm{\rho}^1, \ldots, \bm{\rho}^t)$ and $R^{1:t} \triangleq (R^1(\bm{\rho}^1), \ldots, R^t(\bm{\rho}^t))$ respectively denote the previously selected positions and observed rewards up to block $t$.
According to an array repositioning policy $\pi$, the BS determines the position for block $t+1$ based on $\bm{\rho}^{1:t}$, i.e.,
\begin{eqnarray}
\bm{\rho}^{t+1} \sim \pi(\cdot \mid \bm{\rho}^{1:t}, r^{1:t}).
\end{eqnarray}
The process of sequentially selecting positions and observing rewards continues until the end of block $N_0$.

\subsubsection{Objective and Regret Definition} The objective of the bandit problem is to maximize the cumulative reward $\sum_{t=1}^{N_{0}} R^t(\bm{\rho}^t)$ by designing an array repositioning policy $\pi$, subject to  constraint \eqref{eq:repositioning_time_budget}. 
This objective aligns with identifying the optimal antenna position $\bm{\rho}^\star = \arg\max_{\bm{\rho} \in \mathcal{C}} \bar{R}(\bm{\rho})$, as maximizing the cumulative reward asymptotically favors positions with the highest expected reward.

To evaluate the performance loss of any feasible policy $\pi$ compared to an oracle policy with perfect CSI (which always selects the optimal position $\bm{\rho}^\star$), we adopt the expected regret, which quantifies the cumulative expected performance gap between the two policies over $N_0$ blocks, i.e.,
\begin{align}\label{Eq:regret}
\text{Reg}_{N_{0}}^{\pi} 
&=  \mathbb{E}^{\pi}\Big[\sum_{t=1}^{N_{0}} \big(\bar{R}(\bm{\rho}^\star)- R^t(\bm{\rho}^t)\big)\Big], \nonumber\\
&= N_{0} \bar{R}(\bm{\rho}^\star)  - \sum_{t=1}^{N_{0}} \mathbb{E}^{\pi}\{\bar{R}(\bm{\rho}^t)\},
\end{align}
where the expectation is taken over both the reward randomness and the policy.
It is observed from \eqref{Eq:regret} that minimizing the regret is equivalent to maximizing the expected cumulative reward, since the optimal cumulative reward $N_{0} \bar{R}(\bm{\rho}^\star)$ serves as a constant. 
%In particular, if the regret grows sublinearly with $N_{0}$, the fraction of time spent on suboptimal positions vanishes asymptotically, and the policy converges to the optimal antenna position.
Accordingly, the antenna position selection problem under the bandit framework is formulated as
\begin{subequations}
\begin{eqnarray}
\text{(P1):} \quad \min_{\pi} \quad & \text{Reg}_{N_{0}}^{\pi} \\
\text{s.t.} \quad  & \bm{\rho}^t \in \mathcal{C}, \forall t, \label{cons:position}\\
 \quad & \sum_{t=1}^{N_0-1} \tau_{t,t+1} \le T_{\mathrm{move}}. \label{cons:repositioning_time}
\end{eqnarray}
\end{subequations}

Solving (P1) is challenging due to several fundamental reasons. First, the reward distribution is unknown and must be learned online, which leads to an inherent exploration–exploitation tradeoff. 
Second, constraint \eqref{cons:position} implies that the arm space $\mathcal{C}$ is continuous, resulting in infinitely many candidate positions. 
Third, the repositioning-time constraint \eqref{cons:repositioning_time} couples the decisions across transmission blocks, since frequent position updates incur additional delay, which further complicates the policy design.
To address these challenges, in the section, we will present an efficient online learning algorithm that adaptively balances exploration and exploitation while controlling the repositioning time.

% =========================
\section{Proposed Array Repositioning Policy via Successive Elimination}
\label{sec:algorithm}

In this section, we develop an online array repositioning policy based on successive elimination. 
Before going into the details of the proposed algorithm, we first provide a brief overview of the key design principles.

%% ==============================
\subsection{Algorithm Overview}\label{sec:overview}

\begin{figure*}[t]
\centering
%\refstepcounter{figure}
\begin{minipage}{0.3\textwidth}
    \centering
    \includegraphics[width=\linewidth,height=4cm,keepaspectratio]{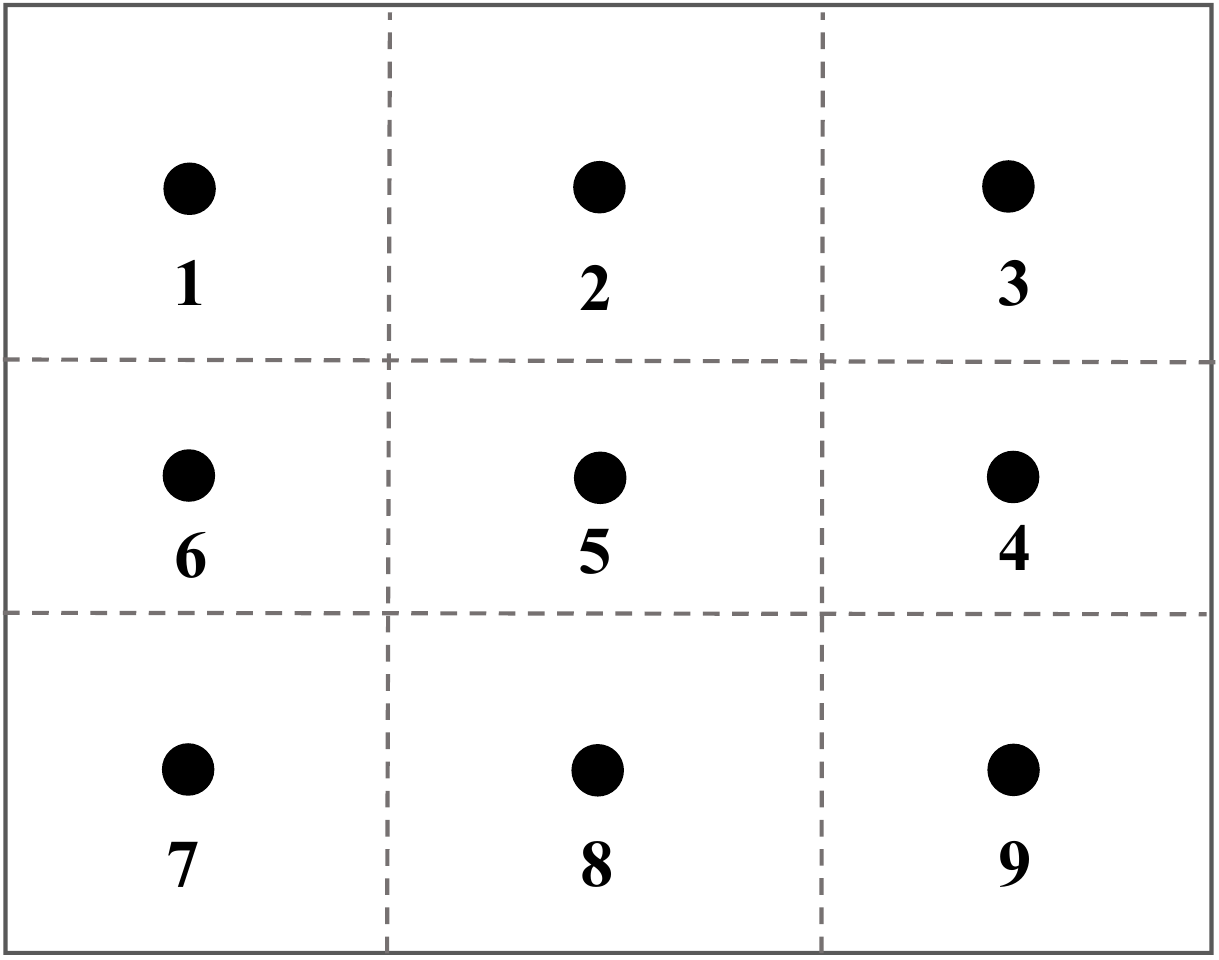}
    \vspace{-1em}      
    \caption{An example of spatial discretization.}
    \label{fig:discretization}
\end{minipage}
\hfill
\begin{minipage}{0.69\textwidth}
    \centering
    \includegraphics[width=\linewidth,height= 5 cm,keepaspectratio]{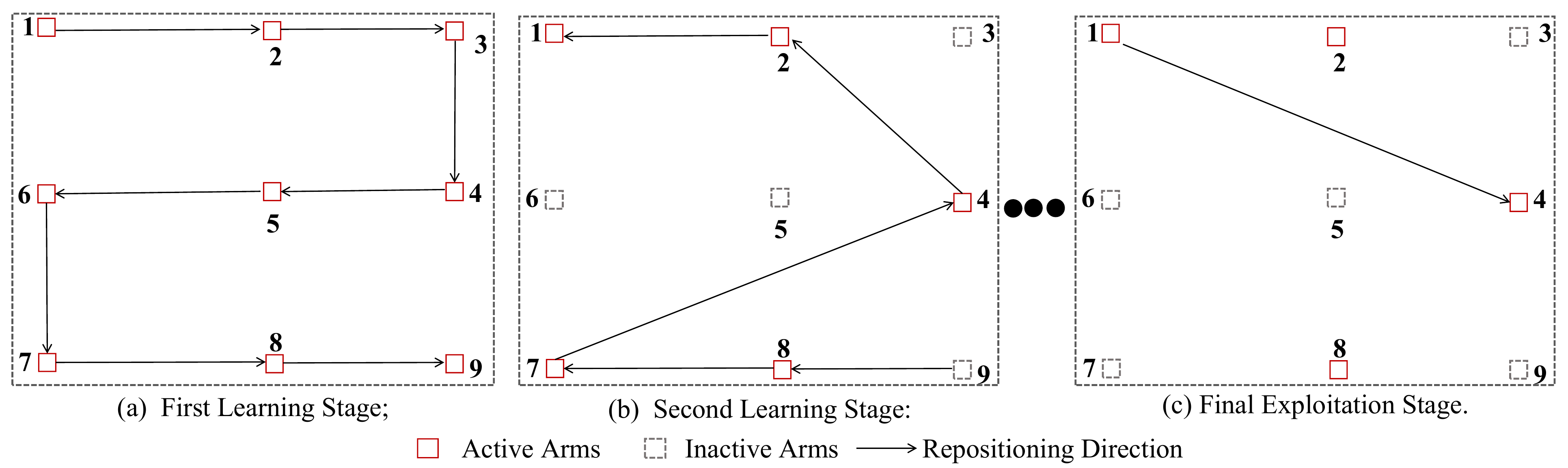}
    \vspace{-2em}
    \caption{An example of the multi-stage learning process. (a) First Stage: All candidate positions are explored. (b) Second Stage: Only the positions that have not been eliminated in the first stage are explored. (c) Final Stage: Repositioning to the best-performing position.}
    \label{fig:algorithm}
\end{minipage}
 \vspace{-2em}
\end{figure*}

%To provide an intuitive understanding of the proposed learning procedure, we outline the key design principles in this subsection.

First, the continuous antenna movement region is discretized into a finite set of candidate positions, transforming the original continuum-armed bandit problem into a finite-armed one. 
Next, based on this discretization, the proposed algorithm operates over multiple learning stages followed by a pure exploitation stage, each consisting of several transmission blocks.
In particular, in each learning stage, all active candidate positions are sequentially explored along a structured traversal path to collect performance observations. At the end of each stage, poorly performing positions are eliminated based on their sampled average rewards. 
As a result, the set of active candidate positions is progressively refined, which reduces the search space and enables more focused learning in later stages.
Finally, at the beginning of the exploitation stage, the position with the highest sampled average reward is selected, and the antenna array is repositioned to this location, where it remains fixed for all remaining transmission blocks.
Overall, the proposed algorithm balances exploration and exploitation under the repositioning-time constraint. The structured traversal path reduces repositioning delay during exploration, while the stage-wise elimination progressively concentrates exploration on high-quality positions.

We use an example to illustrate the key steps of the proposed algorithm
as shown in Fig.~\ref{fig:discretization} and Fig.~\ref{fig:algorithm}.
First, the region $\mathcal{C}$ is partitioned into grids, where the center of each grid is selected as a candidate position (marked by black circles) and indexed along a serpentine traversal path, as shown in Fig.~\ref{fig:discretization}.
Next, in the first stage, all candidate positions are explored along the serpentine traversal path, as shown in Fig.~\ref{fig:algorithm}(a).
After collecting observations, poorly performing positions (marked by black-outlined squares) are eliminated, and the remaining positions are explored in the next stage, as shown in Fig.~\ref{fig:algorithm}(b). 
Finally, as shown in Fig.~\ref{fig:algorithm}(c), the best-performing position is selected (i.e., point $4$ in Fig.~\ref{fig:algorithm}(c)), and the array is directly repositioned to this location from the previous position and remains fixed for the exploitation stage.

\vspace{-0.5em}

\subsection{Detailed Design in the Proposed Algorithm}\label{sec:AlgorithmDetails}

In this subsection, we present the detailed algorithm design.

\subsubsection{Spatial Discretization}\label{sec:discretization}

%To handle the continuous position space $\mathcal{C}$, we discretize it into a finite set of candidate positions, thereby transforming the original continuum-armed bandit problem into a finite-armed one.
The region $\mathcal{C}$ is partitioned into square grids with nominal side length $\epsilon$, and the center of each grid is selected as its representative point, as shown in Fig.~\ref{fig:discretization}.
Since $D_x$ and/or $D_y$ may not be an integer multiple of $\epsilon$, boundary grids may have smaller side lengths. 
The total number of candidate positions is
\begin{eqnarray}\label{Eq:NumPoint}
K_\epsilon = \lceil D_x/\epsilon \rceil \cdot \lceil D_y/\epsilon \rceil,
\end{eqnarray}
and the distance between any two points within the same grid is upper bounded by $\sqrt{2}\epsilon$.
With this discretization, the infinite-armed space $\mathcal{C}$ is 
reduced to a finite-armed space with $K_\epsilon$ arms, where each arm corresponds to a representative point of a grid.
Note that the choice of $\epsilon$ controls the trade-off between approximation accuracy and exploration complexity, which will be discussed in Section~\ref{sec:discussion}.

To facilitate algorithm design, we assign indices to the candidate positions according to a serpentine traversal over them, as illustrated in Fig.~\ref{fig:discretization}.
Specifically, these candidate positions are traversed row by row, with odd-indexed rows visited from left to right and even-indexed rows visited from right to left.
As such, the assigned indices are denoted by $\mathcal{I} = \{1,2,\ldots,K_\epsilon\}$, where each index $i \in \mathcal{I}$ corresponds to a candidate position of grid $i$ (denoted by $\bm{x}_i \in \mathcal{C}$). 
For notational simplicity, in the sequel, we use the index set $\mathcal{I}$ to refer to the finite arm set, and also use arm $i$ and candidate position $\bm{x}_i$ interchangeably for all $i \in \mathcal{I}$.

%% ==============================
\subsubsection{Delay-Aware Multi-Armed Bandit Learning Framework}\label{sec:delay_aware_mab}

To solve the resulting finite-armed bandit problem, we propose a delay-aware position selection policy based on adaptive exploration via successive elimination.

First, we determine the number of learning stages by considering the repositioning delay incurred by exploring different candidate positions.
The total repositioning time required to traverse all candidate positions once along  $\mathcal{I}$ is given by
\begin{eqnarray}\label{eq:switching_cost_bound}
T_\epsilon = \sum_{i=1}^{K_\epsilon-1} {\|\bm{x}_i - \bm{x}_{i+1}\|_2}/{v_{\max}}.
\end{eqnarray}
Let $ \tau_{\max} \triangleq \max_{i, i' \in \mathcal{I}} \frac{\|\bm{x}_i - \bm{x}_{i'}\|_2}{v_{\max}}$
be the maximum repositioning delay between any two candidate positions, which bounds the delay required to move from any position to the final selected position for exploitation. 
After reserving the repositioning delay for the final stage, the number of learning stages is determined by
\begin{eqnarray}\label{Eq:NumStage}
q_\epsilon = \lfloor(T_{\mathrm{move}} - \tau_{\max})/{T_\epsilon} \rfloor.
\end{eqnarray}
Accordingly, the total repositioning delay over all stages is upper bounded by
\begin{eqnarray}\label{eq:total_switching_cost_bound}
q_\epsilon\cdot T_\epsilon + \tau_{\max} \le T_{\mathrm{move}}.
\end{eqnarray}

Next, after determining the number of learning stages, we need to design the epoch schedule, which specifies how the transmission blocks are allocated to different stages.
Following \cite{simchi-levi2019PhaseTransitions}, we divide the $N_{0}$ transmission blocks into $q_\epsilon + 1$ epochs:
\begin{eqnarray}\label{Eq:BatchSchedule}
   [1:N_1], [N_1+1:N_2], \ldots, [N_{q_\epsilon}+1:N_{q_\epsilon+1}],
\end{eqnarray}
where 
$
{N}_b = \big\lfloor K_{\epsilon} \left({N_0}/{K_{\epsilon}}\right)^{\frac{2-2^{-(b-1)}}{2-2^{-q_\epsilon}}} \big\rfloor,
\forall b=1,\ldots,q_\epsilon+1.
$
This schedule allocates more transmission blocks to later stages, allowing more accurate estimation as the set of candidate positions shrinks.

%\vspace*{8pt}
\setlength{\textfloatsep}{7pt} % float（图/表/算法） 和上下正文之间的距离
\setlength{\floatsep}{6pt} % 两个 float（图/表/算法） 之间的距离
\begin{algorithm}[!b]
\caption{Delay-Aware Successive Elimination (DA-SE)}
\label{alg:SASE}
\begin{algorithmic}[1]

\STATE \textbf{Input:} $\mathcal{C}$, $T_{\mathrm{move}}$, $N_0$, $L_c$, and $\epsilon$.

\STATE \textbf{Spatial Discretization:} Construct the discretized arm set $\mathcal{I}$ and the corresponding candidate positions $\{\bm{x}_i\}_{i \in \mathcal{I}}$.

\STATE Compute the number of learning stages $q_\epsilon$ as in \eqref{Eq:NumStage}.

\STATE \textbf{Initialization:} 
$\mathcal{A}_1 = \mathcal{I} = \{1,\ldots,K_\epsilon\}$.

\FOR{$b = 1, \ldots, q_\epsilon$}

    \STATE Let $n_b = \left\lfloor {(N_b - \bar{N}_{b-1})}/{|\mathcal{A}_b|} \right\rfloor$.

    \STATE \textbf{Exploration:}
    Each arm in $\mathcal{A}_b$ is selected for $n_b$ consecutive blocks, and the arms are     traversed in the predefined serpentine order:
    \begin{itemize}
        \item ascending order if $b$ is odd,
        \item descending order if $b$ is even.
    \end{itemize}

    \STATE \textbf{Performance Estimation:}
    Compute $\mathrm{UCB}_{\bar{N}_b}(i)$, $\mathrm{LCB}_{\bar{N}_b}(i)$ for all $i \in \mathcal{A}_b$ as in \eqref{Eq:UCB} and \eqref{Eq:LCB}.

    \STATE \textbf{Elimination:} Update the active arm set $\mathcal{A}_{b+1} $ via \eqref{eq:elimination_rule}.
\ENDFOR

\STATE \textbf{Pure Exploitation Stage:}
obtain the best-performing arm $i^\star $  via \eqref{eq:final_selection},
and use position $\bm{x}_{i^\star}$ for all remaining blocks.
\end{algorithmic}
\end{algorithm}

Given the stage schedule in \eqref{Eq:BatchSchedule}, we detail how the BS performs exploration and elimination within each learning stage.
In particular, for stage $b$, $1 \leq  b \leq q_\epsilon$,  let $\mathcal{A}_b \subseteq \mathcal{I}$ denote the set of active arms at the beginning of stage $b$, which is initialized as $\mathcal{A}_1 = \mathcal{I}$.
Each stage $b$, $  1 \leq  b \leq q_\epsilon$, consists of three key steps: exploration, performance estimation, and elimination, which are described as follows.
\begin{enumerate}
\renewcommand{\labelenumi}{\roman{enumi})}
\item \textbf{Exploration:} 
Let $\{i_{1}, \ldots, i_{|\mathcal{A}_b|}\}$ denote the elements of $\mathcal{A}_b$ sorted in ascending order. 
In stage $b$, the BS pulls the arms in $\mathcal{A}_b$ according to the following rule. 
If $b$ is odd, the arms in $\mathcal{A}_b$ are explored in ascending order, starting from $i_{1}$ and proceeding sequentially to $i_{|\mathcal{A}_b|}$; otherwise, they are explored in descending order, starting from $i_{|\mathcal{A}_b|}$ and proceeding sequentially to $i_{1}$. 

Furthermore, the actual total number of used blocks up to the end of stage $b-1$, denoted by  $\bar{N}_{b-1}$,  is given by
\begin{eqnarray}
\bar{N}_{b-1} = \sum_{j=1}^{b-1} |\mathcal{A}_j| n_j, 1 \leq  b \leq q_\epsilon.
\end{eqnarray}
Based on the above order, each arm in $\mathcal{A}_b$  is explored for ${n}_b$ consecutive blocks, which is given by
\begin{eqnarray}\label{Eq:numUsedRound}
{n}_b = \lfloor ({{N}_b - \bar{N}_{b-1}})/{|\mathcal{A}_b|} \rfloor, 1 \leq  b \leq q_\epsilon,
\end{eqnarray}
where $\bar{N}_{b} \le N_{b}$ holds due to the floor operation.

\item \textbf{UCB and LCB Update:} 
For each block $t = 1, \ldots, N_0$, let $a_t \in \mathcal{I}$ denote the arm selected at block $t$. 
Define
\begin{eqnarray}
\bar{n}_t(i) \triangleq \sum_{s=1}^{t} \mathbf{1}\{a_s = i\}, 1 \leq t \leq N_0, \forall i \in \mathcal{I},
\end{eqnarray}
as the total number of times that arm $i$ has been selected up to block $t$. 
Based on all observations collected up to block $t$, the sampled average reward of arm $i$, denoted by $\mu_t(i)\in \mathbb{R}$, is given by
\begin{eqnarray}
\!\!\!\!\!\mu_t(i) \!=\! \frac{\sum_{s=1}^{t} R^s(i) \mathbf{1}\{a_s = i\}}{\bar{n}_t(i)}, 1 \! \leq t\!  \leq N_0, \forall i \in \mathcal{I}, 
\end{eqnarray}
where $R^s(i)$ denotes the observed reward of arm $i$ (i.e., MA position ${\bm x}_i$) at block $s$, which is given in \eqref{Eq:Sum_Rate_block}.

To evaluate the performance of each candidate position, we estimate both its average reward and the associated uncertainty.
The upper and lower confidence bounds (UCB/LCB) provide an optimistic and pessimistic estimate of the achievable performance, respectively.
In particular, up to block $\bar{N}_b$ at the end of stage $b$, $1 \leq  b \leq q_\epsilon$, the UCB and LCB for arm $i$, $\forall i\in \mathcal{A}_b$,  are computed as
\begin{eqnarray}
\mathrm{UCB}_{\bar{N}_b}(i) & = & \mu_{\bar{N}_b}(i) \!+\! {\mu}_{\max}\sqrt{{6\log T}/{n_{\bar{N}_b}(i)}},   \label{Eq:UCB}\\ 
\mathrm{LCB}_{\bar{N}_b}(i) & =& \mu_{\bar{N}_b}(i) \!-\!  {\mu}_{\max}\sqrt{{6\log T}/{n_{\bar{N}_b}(i)}},  \label{Eq:LCB}
\end{eqnarray}
where ${\mu}_{\max}$ denotes an upper bound on the mean rewards of all arms in $\mathcal{I}$.
For any arm $i \notin \mathcal{A}_b$, its confidence bounds remain unchanged from the previous stage.

\item \textbf{Elimination:}  If the best-case performance of an arm is worse than the worst-case performance of another arm, it can be safely discarded.
Accordingly, at the end of stage $b$, $1 \leq  b \leq q_\epsilon$, the subset of active arms is updated as 
\begin{eqnarray} \label{eq:elimination_rule}
\!\!\!\mathcal{A}_{b+1}
=
\big\{
i \in \mathcal{A}_b:
\mathrm{UCB}_{\bar{N}_b}(i)
\ge
\max_{j \in \mathcal{A}_b} \mathrm{LCB}_{\bar{N}_b}(j)
\big\}.
\end{eqnarray}
%This rule eliminates statistically suboptimal arms while ensuring that the good arm is retained with high probability.
\end{enumerate}

%The above exploration and elimination procedure progressively refines the set of candidate positions. 
Finally, after the $q_\epsilon$ learning stages, the algorithm proceeds to the final stage, where the arm with the highest sampled mean reward is selected, i.e.,
\begin{eqnarray}\label{eq:final_selection}
i^\star = \arg\max_{i \in \mathcal{A}_{q_\epsilon+1}} \mu_{\bar{N}_{q_\epsilon}}(i),
\end{eqnarray}
and is used for all remaining transmission blocks.

%%========================

\vspace{-0.5em}
\subsection{Discussion} \label{sec:discussion}

To solve problem (P1), the overall procedure is summarized in Algorithm~\ref{alg:SASE}.
A key design parameter in the proposed framework is  $\epsilon$, which directly affects both the learning process and the repositioning cost. 
%To ensure the efficient operation of Algorithm~\ref{alg:SASE}, the parameter $\epsilon$ must satisfy two conditions.
First, $K_\epsilon < N_0$ is required to to guarantee that all arms can be explored once. 
Second, $q_\epsilon \ge 1$ is required to ensure that at least one complete learning stage can be executed.
%to ensure the feasibility of the stage-based exploration under the repositioning delay budget, 
%the number of learning stages must satisfy $q_\epsilon \ge 1$, 
%which guarantees that at least one complete learning stage can be executed.
In the following, we present a sufficient condition on $\epsilon$ under which both requirements are satisfied.

\begin{proposition}\label{Propos:EpsilonLowerBound}
Provided that $N_0 > 2$ and $T_{\mathrm{move}} > \frac{(D_x+D_y+\sqrt{D_x^2+D_y^2})}{v_{\max}}$, 
if
\begin{eqnarray}\label{Neq:EpsilonLowerBound}
\epsilon \ge \max\left\{ 
\epsilon_{\min,1},
\epsilon_{\min,2} 
\right\},
\end{eqnarray}
where  $\epsilon_{\min,1} \!\!=\!\! \frac{
D_x+D_y+
\sqrt{(D_x+D_y)^2 + 4D_xD_y(N_0-1)}
}
{2(N_0-1)}$, and $\epsilon_{\min,2} = \frac{D_xD_y}{T_{\mathrm{move}} v_{\max} - (D_x+D_y+\sqrt{D_x^2+D_y^2})}$,
then both conditions $K_\epsilon < N_0$ and $q_\epsilon \ge 1$ are satisfied.
\end{proposition}

\begin{proof}
The first condition follows from $K_\epsilon \le (D_x/\epsilon + 1)(D_y/\epsilon + 1) \le N_0$. 
Secondly, 
$
q_\epsilon = \big\lfloor(T_{\mathrm{move}} - \tau_{\max}) / T_\epsilon \big\rfloor \ge 1
$
requires $T_{\mathrm{move}} - \tau_{\max} \ge T_\epsilon$. 
Using the bounds $\tau_{\max} \le {\sqrt{D_x^2+D_y^2}}/{v_{\max}}$ and 
$T_\epsilon \le {(K_\epsilon - 1)\epsilon}/{v_{\max}}$, 
and substituting $K_\epsilon \le (D_x/\epsilon + 1)(D_y/\epsilon + 1)$, the result follows.
\end{proof}
Note that because only active arms needs to be explored within each learning stage, the resulting repositioning delay is upper bounded by $T_\epsilon$, with equality only in the first stage. Therefore, \eqref{eq:total_switching_cost_bound} holds for any $\epsilon$ satisfying \eqref{Neq:EpsilonLowerBound}, which guarantees the feasibility of the proposed algorithm under the repositioning-time constraint.

% =========================
\section{Simulation Results}\label{sec:simul}

Simulation results are presented in this section to evaluate the performance of our proposed algorithm.
In the simulations, a 3D Cartesian coordinate system is considered, where the $z$-axis is perpendicular to the XL-MA movement plane. 
The movement region is given by $\mathcal{C}=[-D_x/2,D_x/2]\times[D_{o,y},D_{o,y}+D_y]$, 
where $D_x=D_y=D=30$ m and $D_{o,y}=10$ m denotes the offset along the $y$-axis.
Furthermore, users are randomly distributed in the 3D coverage region. 
Specifically, one-third of the users are randomly located on the $x$-$z$ plane with distances to the origin ranging from 5 m to 30 m, 
while the remaining users are uniformly distributed inside a cubic building located at $[17.5,\,30,\,12.5]$ m, with a height of 30 m and a base side length of 15 m. 
The number of users is $K_{\mathrm{UE}}=18$, and the transmit power per user is $P_k=10$ dBm. 
The maximum movement speed is $v_{\max}=10$ m/s. 
The carrier frequency is $f_c=30$ GHz, corresponding to a wavelength $\lambda_c=0.01$ m, and the noise power is $\sigma^2=-80$ dBm. 
The array size is $M=6\times 6$, and $d_H=d_V=\lambda_c/2$.

To facilitate fast identification of favorable MA positions, we set $L_c=1$. 
User locations are randomly generated at each coherence interval under a LoS channel model, resulting in stochastic rewards across positions and blocks.
For the array repositioning policy design, the discretization parameter is set as 
$\epsilon = \frac{\lceil \log_2 \log_2 N_0 \rceil D^2}{T_{\mathrm{move}} v_{\max} - (2\lceil \log_2 \log_2 N_0 \rceil+\sqrt{2})D}$, 
which is obtained from the theoretical analysis and omitted for brevity.
For performance evaluation, $\bar{R}(\bm{\rho}^\star)$ is obtained via exhaustive search over a 2D grid of $\mathcal{C}$ with resolution $0.1$ m.

\begin{figure}[t] 
    \centering
    \includegraphics[width=1\linewidth, height= 5cm, keepaspectratio]{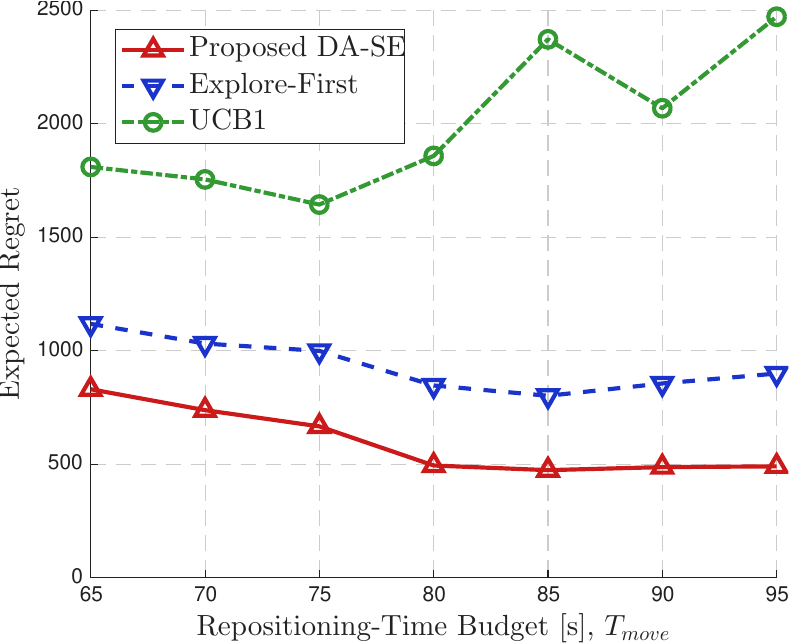} 
    \vspace{-1em}
    \caption{Expected regret versus repositioning budget $T_{\mathrm{move}}$.}
    \label{fig:Regret_S} 
    \vspace{-0.5em}
\end{figure}

\begin{figure}[t] 
    \centering
    \includegraphics[width=1\linewidth, height= 5 cm, keepaspectratio]{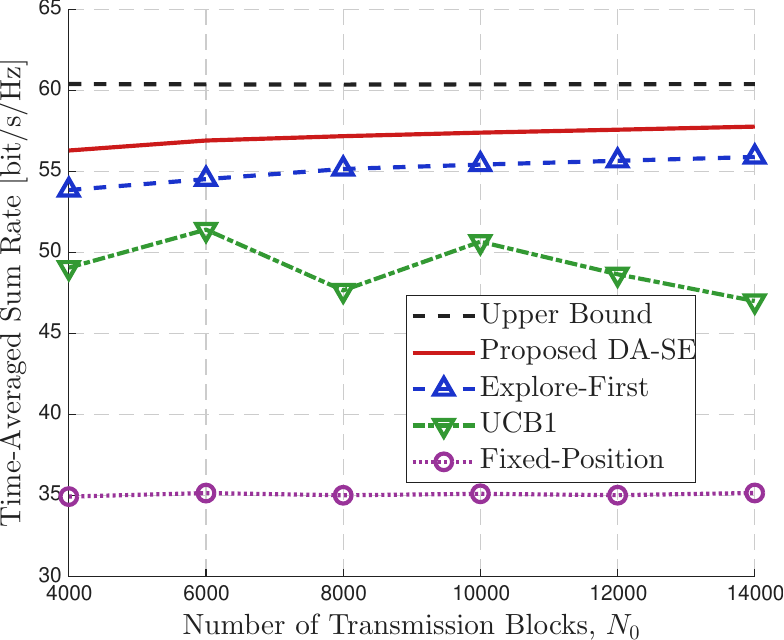} 
     \vspace{-0.5em}
    \caption{Time-averaged sum-rate versus number of Transmission Blocks $N_0$.}
    \label{fig:AverageSumRate_T} 
    \vspace{-0.5em}
\end{figure}

Fig.~\ref{fig:Regret_S} shows the normalized expected regret versus the repositioning budget $T_{\mathrm{move}}$ with $N_0=10^4$. 
We compare the proposed DA-SE policy with two online baselines: \textit{Explore-First}, which uniformly explores all arms in $\mathcal{I}$ in only one learning stage by setting $q_\epsilon = 1$; and \textit{UCB1}, which applies the classical UCB1 algorithm \cite{lattimore2020BanditAlgorithms} to first explore each arm in $\mathcal{I}$ once, and thereafter select the arm with the highest UCB at each transmission block.
Compared to the two baselines, the proposed DA-SE policy achieves the lowest regret, thanks to its adaptive exploration strategy and efficient use of the repositioning budget.
Moreover, the regret of DA-SE decreases as $T_{\mathrm{move}}$ increases, benefiting from finer discretization and more effective elimination of suboptimal positions.

Fig.~\ref{fig:AverageSumRate_T} shows the time-averaged sum rate computed as $\hat{R}_{\mathrm{avg}}(N_0)=\frac{1}{N_0}\sum_{t=1}^{N_0} R^t(\bm{\rho}^t)$ versus $N_0$ with $T_{\mathrm{move}}=80$ s. 
In addition to the online benchmarks, we consider two offline baselines: \textit{Upper Bound}, which always selects the optimal position with mean reward $\bar{R}^\star$, and \textit{Fixed-Position}, which keeps the antenna at the center without repositioning.
It is observed that the proposed DA-SE policy achieves the best performance and approaches the upper bound, demonstrating its ability to learn near-optimal positions. 
In contrast, explore-first and UCB1 exhibit inferior performance due to non-adaptive exploration and excessive mobility, respectively. 
The fixed-position benchmark yields the lowest performance, highlighting the importance of mobility and adaptive learning.

\section{Conclusion}\label{sec:conclusion}

In this paper, we studied online antenna position optimization for XL-MA-enabled uplink multi-user communication systems under limited repositioning-time budget and without prior channel knowledge. 
We developed a block-based transmission protocol to capture the interplay between data transmission and antenna positioning, and formulated the problem as a mobility-constrained continuum-armed bandit. 
To solve the resulting problem, we proposed a DA-SE policy that enables efficient exploration by successively eliminating suboptimal positions. 
Simulation results showed that the proposed approach significantly outperforms benchmark schemes in terms of expected regret and time-averaged sum rate.

%%============文献以及作者信息==============

\end{document}